\documentclass[aps,prl,reprint,amsmath,amssymb,superscriptaddress,longbibliography]{revtex4-2}
\usepackage{graphicx,bm}
\usepackage[colorlinks=true,linkcolor=blue,citecolor=blue,urlcolor=blue]{hyperref}
\begin{document}
\title{Observation of Critical Entanglement in Non-Hermitian Topological Phases}
\author{Jia-Hui Zhang}
\email{jiahuizh216@126.com}
\affiliation{College of Physics and Electronic Engineering, Shanxi Normal University, Taiyuan, Shanxi 030031, China}
\author{Jianning Han}
\email{hanjn46@nuc.edu.cn}
\affiliation{College of Physics and Electronic Engineering, Shanxi Normal University, Taiyuan, Shanxi 030031, China}
\date{\today}

\begin{abstract}
Topologically distinct Hermitian critical states can share the
same logarithmic scaling of entanglement entropy yet exhibit
different entanglement spectra. A fundamental question is
whether these signatures of criticality and topology survive
the opening of a point gap induced by non-Hermiticity.
Here, we experimentally demonstrate that critical entanglement
extends beyond Hermitian phase boundaries into non-Hermitian
point-gap phases. Using topolectrical circuits, we realize a
nonreciprocal Su--Schrieffer--Heeger lattice with tunable
long-range hoppings. By reconstructing the time-evolution
operator from measured voltage dynamics, we resolve the
complex energy spectra and biorthogonal entanglement properties.
We find that the point-gap phases with winding numbers
$W=1/2$ and $3/2$ both retain the logarithmic entanglement
scaling characteristic of Hermitian critical states, in sharp
contrast to the area-law behavior of line-gap phases.
Despite their shared logarithmic scaling, only the $W=3/2$
phase hosts a pair of midgap entanglement modes, mirroring
the topological distinction between their Hermitian critical
counterparts. Our findings open new avenues for exploring
critical entanglement at the intersection of topology,
criticality, and non-Hermiticity.
\end{abstract}
\maketitle

\emph{Introduction}.---Topology provides a fundamental framework for classifying distinct phases of matter~\cite{Hasan2010,Qi2011,Bradlyn2017,Wen2019}. Conventionally, topological phases are characterized by quantized topological invariants defined in the presence of a bulk energy gap. Recent theoretical advances, however, have extended the notion of topology to gapless critical systems, revealing that nontrivial topology can persist even at quantum critical points~\cite{Verresen2018,Scaffidi2017,Verresen2021,Yu2022,Yu2024Fidelity,Thorngren2021,Yu2026Review}. Remarkably, topologically nontrivial critical states can host protected edge modes even in the absence of a bulk energy gap~\cite{Verresen2018,Scaffidi2017,Verresen2021,Yu2022,Zhong2024,Zhou2025}, challenging the conventional understanding of topological phases. Furthermore, gapless critical states can be topologically distinct, allowing topological phase transitions to occur along critical phase boundaries~\cite{Verresen2018,Zhou2025,Kumar2023}. Entanglement provides a powerful means of characterizing both the criticality and topology of these states. While the logarithmic scaling of entanglement entropy reflects their critical nature~\cite{Vidal2003,Lin2024Entropy}, the entanglement spectrum distinguishes topologically trivial and nontrivial critical states~\cite{Li2008,Fidkowski2010,Yu2024ES,Zhong2025,Guo2026ES}. Recent experimental observations of critical topology and critical topological phase transitions~\cite{Lin2026Critical,Cheng2026} have further stimulated interest in the interplay between topology and quantum criticality.

\begin{figure}[t]
\centering
\includegraphics[width=.5\textwidth]{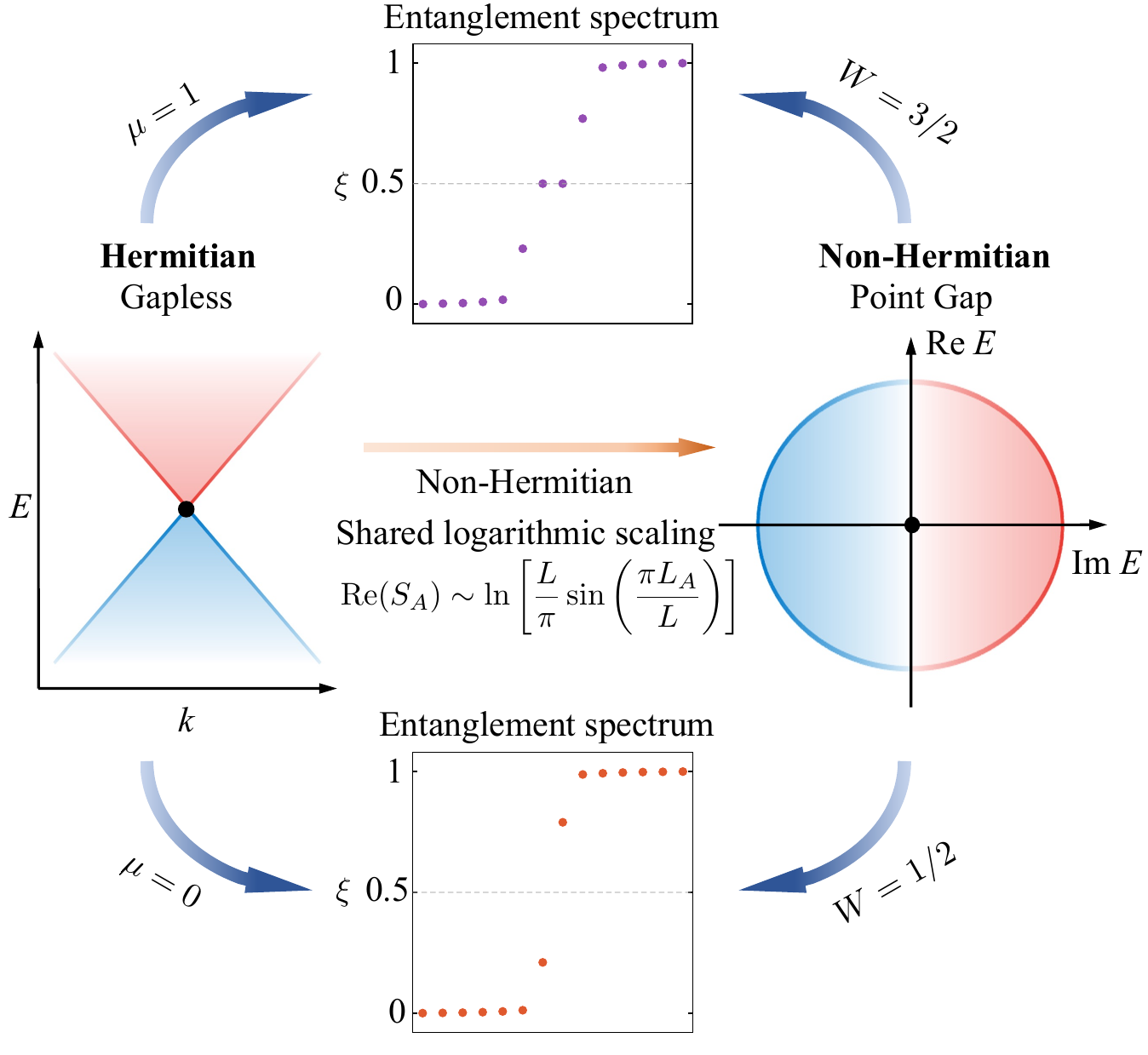}
\caption{Entanglement correspondence between Hermitian critical
states and non-Hermitian point-gap phases.
The topologically trivial ($\mu=0$) and nontrivial ($\mu=1$)
Hermitian critical states correspond to non-Hermitian point-gap
phases with winding numbers $W=1/2$ and $3/2$, respectively.
A pair of topological midgap entanglement modes near $\xi=1/2$
appears only in the $\mu=1$ critical state and its $W=3/2$
point-gap counterpart. All four cases share logarithmic entanglement entropy scaling, $\mathrm{Re}\,(S_A)\sim\ln[(L/\pi)\sin(\pi L_A/L)]$, under periodic boundary conditions.}
\label{fig1}
\end{figure}

\begin{figure*}[t]
\centering
\includegraphics[width=.9\textwidth]{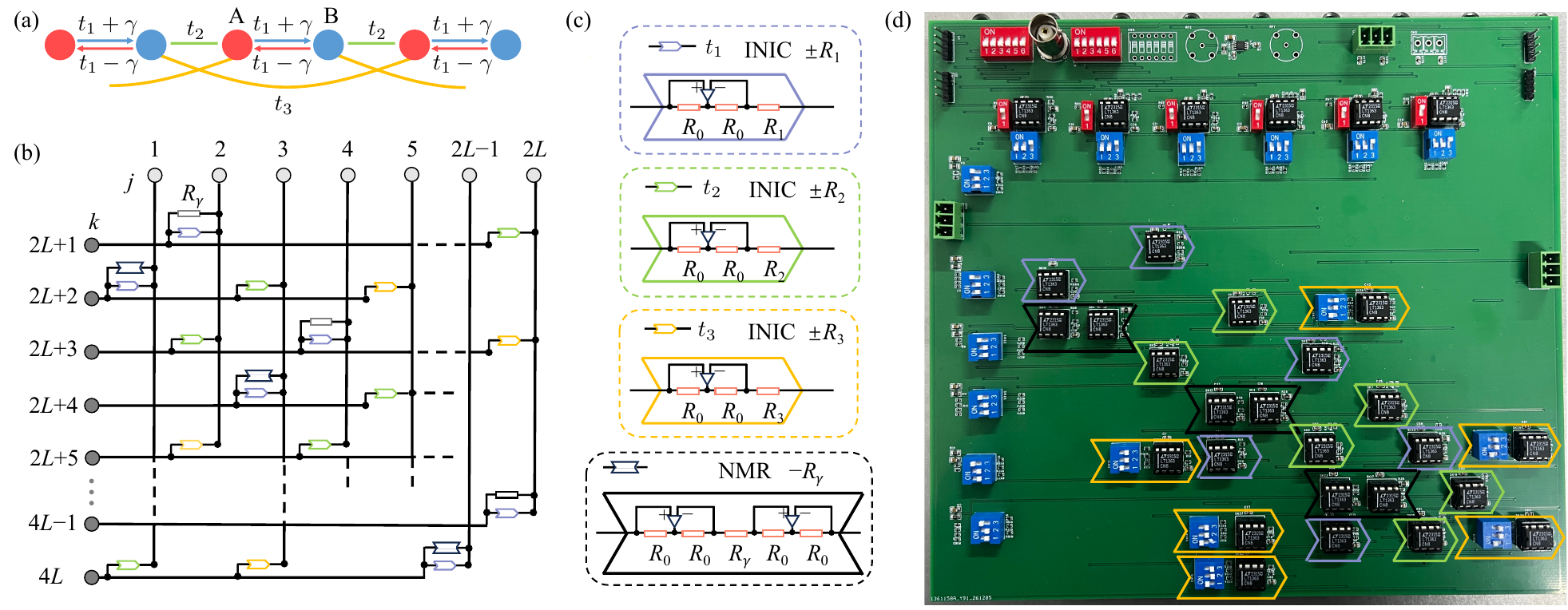}
\caption{Non-Hermitian lattice model and its dynamical implementation
in topolectrical circuits.
(a) SSH lattice with long-range hoppings, nonreciprocal intracell
hoppings $t_1\pm\gamma$, and reciprocal intercell hoppings $t_2$ and
$t_3$.
(b) Circuit connectivity under periodic boundary conditions. Nodes
$1,\ldots,2L$ and $2L+1,\ldots,4L$ encode the real and imaginary
components of the wave function, respectively.
(c) Circuit modules: impedance converters with current inversion
(INICs) implement the reciprocal hoppings with resistances
$R_1$, $R_2$, and $R_3$, while positive and negative resistances
$\pm R_\gamma$ introduce intracell nonreciprocity.
(d) Photograph of the circuit board, with colored outlines
indicating the modules in (c).}
\label{fig2}
\end{figure*}

In parallel, the introduction of non-Hermiticity has substantially enriched the landscape of topological phases, giving rise to unique phenomena beyond the Hermitian paradigm, such as point-gap topology, exceptional points, and the non-Hermitian skin effect~\cite{Gong2018,Shen2018,Kawabata2019,Yao2018,Okuma2020,Bergholtz2021}. In particular, one-dimensional non-Hermitian systems can host distinct topological phases characterized by integer and half-integer winding numbers~\cite{Yin2018,Jiang2018,Lin2025Quench}. These unconventional topological phenomena have been experimentally explored in various platforms, including photonic systems~\cite{Xiao2017,Zhan2017,Xiao2020,Weidemann2020,Wang2021Braid,Wang2021NonBloch,Lin2022Anderson,Xue2024,Yang2025Half}, acoustic systems~\cite{Gao2020,Zhang2021Acoustic,Zhang2023Braids,Zhang2023ThreeBand,Wu2024,Hu2025}, atomic systems~\cite{Liang2022,Zhao2025,Yue2026,Zhang2026Rydberg}, trapped ions~\cite{Cao2023}, superconducting quantum circuits~\cite{Zhang2025Superconducting}, and topolectrical circuits~\cite{Helbig2020,Hofmann2020,Zou2021,Zhang2023Circuit,Cao2024}. Meanwhile, the notion of quantum entanglement has been extended to non-Hermitian systems within the biorthogonal framework, revealing unconventional topological features in entanglement spectra and anomalous scaling behaviors of entanglement entropy~\cite{Herviou2019,Zhang2026Polarization,Guo2021,Okuma2021,Lee2022,OrtegaTaberner2022,Hsieh2023,Zhou2024FloquetEntanglement,
Zhou2024KitaevEntanglement,
Zhou2024QuasicrystalEntanglement,Liu2025}. Recent experiments in electrical circuits have further demonstrated exceptional bound states and simulated negative entanglement entropy scaling~\cite{Zou2024,Zou2025}. In systems with sublattice symmetry, a topological
correspondence has been established between Hermitian
critical states and non-Hermitian point-gap phases,
which also extends to the topological features of their
entanglement spectra~\cite{OrtegaTaberner2023}.
The recent experimental observation of topologically distinct critical states~\cite{Lin2026Critical,Cheng2026} naturally raises the question of whether critical entanglement can persist beyond Hermitian phase boundaries and be experimentally observed within non-Hermitian point-gap phases.

Here, we experimentally observe critical entanglement
in topologically distinct non-Hermitian point-gap
phases using topolectrical circuits.
We realize a nonreciprocal Su--Schrieffer--Heeger
(SSH) lattice with tunable long-range hoppings under
periodic boundary conditions (PBCs).
By reconstructing the time-evolution operator from
the measured voltage dynamics, we extract the complex
energy spectra and the left and right eigenstates,
from which we determine the biorthogonal entanglement
spectra and entanglement entropies.
We find that the point-gap phases with winding numbers
$W=1/2$ and $3/2$ both retain the logarithmic
entanglement scaling characteristic of Hermitian
critical states, in contrast to the area-law behavior
of the line-gap phases.
Despite their shared logarithmic scaling, the two
point-gap phases exhibit distinct entanglement spectra.
A pair of midgap entanglement modes emerges only in
the $W=3/2$ phase, mirroring the distinction between
the topologically trivial ($\mu=0$) and nontrivial
($\mu=1$) Hermitian critical states (Fig.~\ref{fig1}).
Our results reveal that non-Hermiticity can extend
critical entanglement beyond Hermitian phase boundaries
into point-gap phases while preserving the distinct
topological signatures of the corresponding Hermitian
critical states.

\begin{figure*}[t]
\centering
\includegraphics[width=\textwidth]{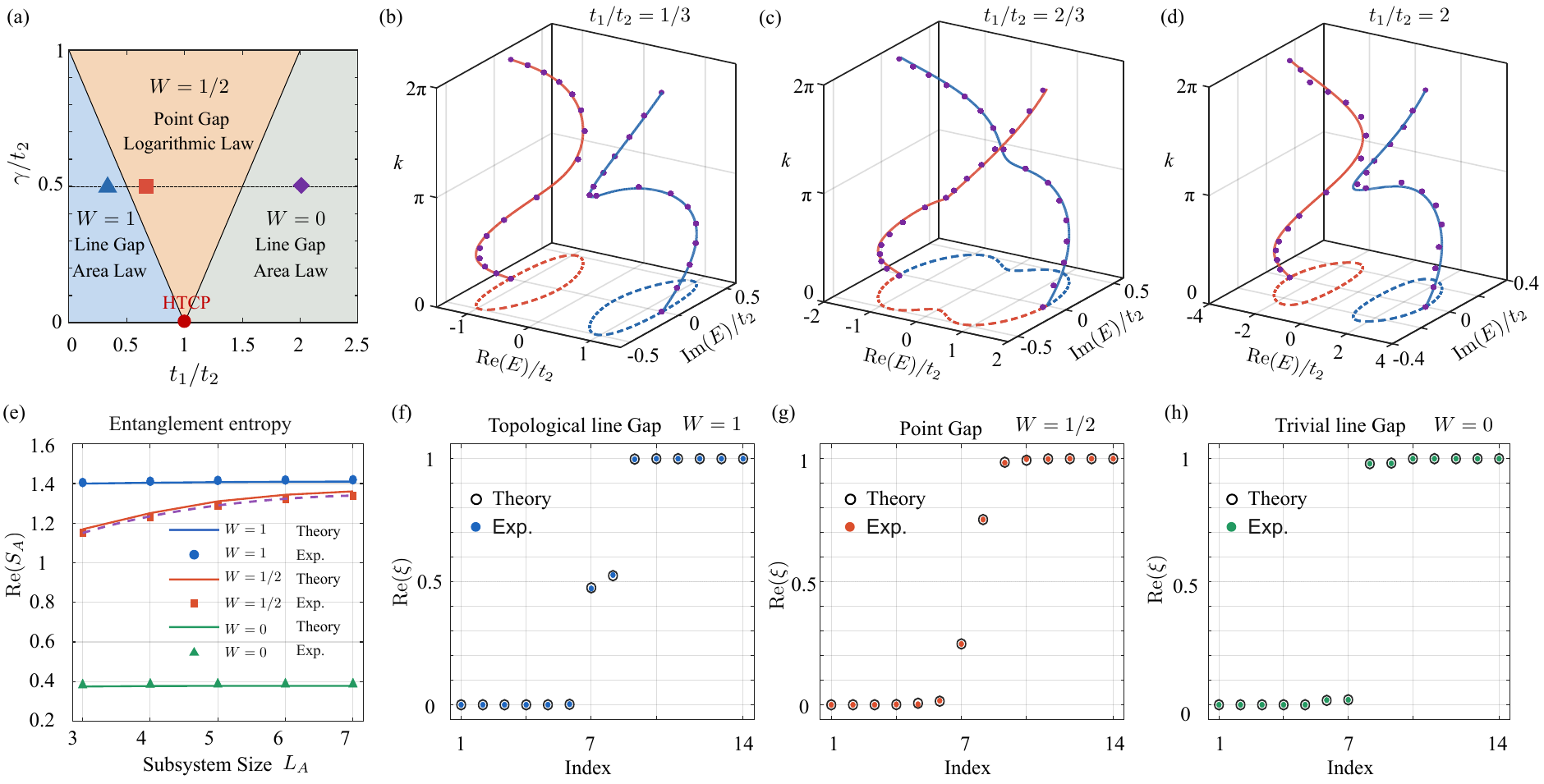}
\caption{Topology and entanglement of the non-Hermitian SSH model
($t_3=0$).
(a) Topological phase diagram in the $(t_1/t_2,\gamma/t_2)$ plane.
The Hermitian trivial critical point (HTCP) has $\mu=0$.
Colored symbols mark the experimental parameters.
(b)--(d) Complex energy spectra for $t_1/t_2=1/3$, $2/3$, and $2$,
respectively, with $\gamma/t_2=1/2$.
Solid curves and symbols denote theoretical predictions and
experimental results, respectively. Dashed curves show the
projections onto the complex energy plane.
(e) Real part of the entanglement entropy as a function of
subsystem size $L_A$. The logarithmic reference for the point-gap
phase with $W=1/2$ is
$\operatorname{Re}S_A=\frac{1}{3}\ln[(L/\pi)\sin(\pi L_A/L)]+b$.
The purple dashed curve represents a logarithmic fit to the
experimental data with a free prefactor.
(f)--(h) Real parts of the entanglement spectra corresponding
to (b)--(d), respectively, for $L_A=7$.
The total system size is $L=15$.}
\label{fig3}
\end{figure*}

\emph{Model and dynamical implementation}.---
We consider a one-dimensional non-Hermitian SSH lattice
with long-range hoppings and two sublattice sites,
$A$ and $B$, per unit cell (Fig.~\ref{fig2}(a)).
Under periodic boundary conditions, the Bloch Hamiltonian reads
\begin{equation}
H(k)=\begin{pmatrix}
0&q_+(k)\\
q_-(k)&0
\end{pmatrix},
\label{eq:H}
\end{equation}
where $q_\pm(k)=t_1\mp\gamma+t_2e^{\pm ik}
+t_3e^{\pm 2ik}$.
Here, $t_1\pm\gamma$ denote the nonreciprocal intracell
hoppings, while $t_2$ and $t_3$ denote the reciprocal
intercell hoppings. The topology of the model is characterized by the
winding number $W$~\cite{Yin2018,Lin2025Quench,OrtegaTaberner2023}.
The Hamiltonian obeys sublattice symmetry,
$\sigma_z H(k)\sigma_z=-H(k)$, and its complex
eigenenergies are given by
$E_\pm(k)=\pm\sqrt{q_+(k)q_-(k)}$.

Electrical circuits provide a versatile platform for simulating
quantum dynamics and non-Hermitian phenomena~\cite{Pan2021Search,
Zhang2022Hitting,Zhang2024Games,Chen2025Review,Pan2025Chirality,
Zhou2025Sensor}. We encode the complex lattice wave function in
two sets of circuit-node voltages (Fig.~\ref{fig2}(b)),
\begin{equation}
|\psi(t)\rangle=\bm V_R(t)+i\bm V_I(t),
\label{eq:wavefunction}
\end{equation}
where the $2L$-component voltage vectors $\bm V_R(t)$ and
$\bm V_I(t)$ encode the real and imaginary parts of the
wave function, respectively. Here, $L$ denotes the number
of unit cells. The reciprocal hoppings are realized using impedance
converters with current inversion (INICs), whereas
positive and negative resistances introduce intracell
nonreciprocity, as shown in Figs.~\ref{fig2}(c) and \ref{fig2}(d).
The hopping parameters are given by $t_i=(C_0R_i)^{-1}$ ($i=1,2,3$) and
$\gamma=(C_0R_\gamma)^{-1}$, where $C_0$ is the
grounding capacitance.
Details of the circuit design and experimental
parameters are provided in the Supplemental
Material.

The circuit dynamics are governed by
\begin{equation}
i\partial_t|\psi(t)\rangle=
(H-i\kappa I)|\psi(t)\rangle,
\label{eq:dynamics}
\end{equation}
where $H$ is the real-space representation
of Eq.~\eqref{eq:H} and $\kappa$ denotes the uniform
loss rate.
The uniform loss shifts the complex-energy spectrum
by $-i\kappa$ without affecting the left and right
eigenstates. Consequently, the biorthogonal entanglement
properties remain unchanged for a fixed occupation.
The grounding configurations and the loss rates used
in different experimental configurations are detailed
in the Supplemental Material.

To reconstruct the lattice Hamiltonian, we independently
excite the $A$ and $B$ sites of a reference unit cell
and record the voltage dynamics at all nodes.
Exploiting the translational symmetry of the lattice
under PBCs, we reconstruct the full $2L\times2L$
time-evolution operator $U_{\rm exp}(T)$ from these two
initial excitations.
The experimental Hamiltonian is then obtained as
\begin{equation}
H_{\rm exp}=\frac{i}{T}\operatorname{Log}U_{\rm exp}(T)
+i\kappa I,
\label{eq:reconstruction}
\end{equation}
where $T=0.48~\mathrm{ms}$ is the evolution time
and $\operatorname{Log}$ denotes the principal matrix
logarithm.
Transforming $H_{\rm exp}$ into momentum space yields
the complex-energy spectra and the corresponding left
and right eigenstates, from which we reconstruct the
biorthogonal entanglement properties.
Details of the reconstruction procedure and the
measured voltage dynamics are provided in Secs.~III
and VII of the Supplemental Material, respectively.

\begin{figure*}[t]
\centering
\includegraphics[width=\textwidth]{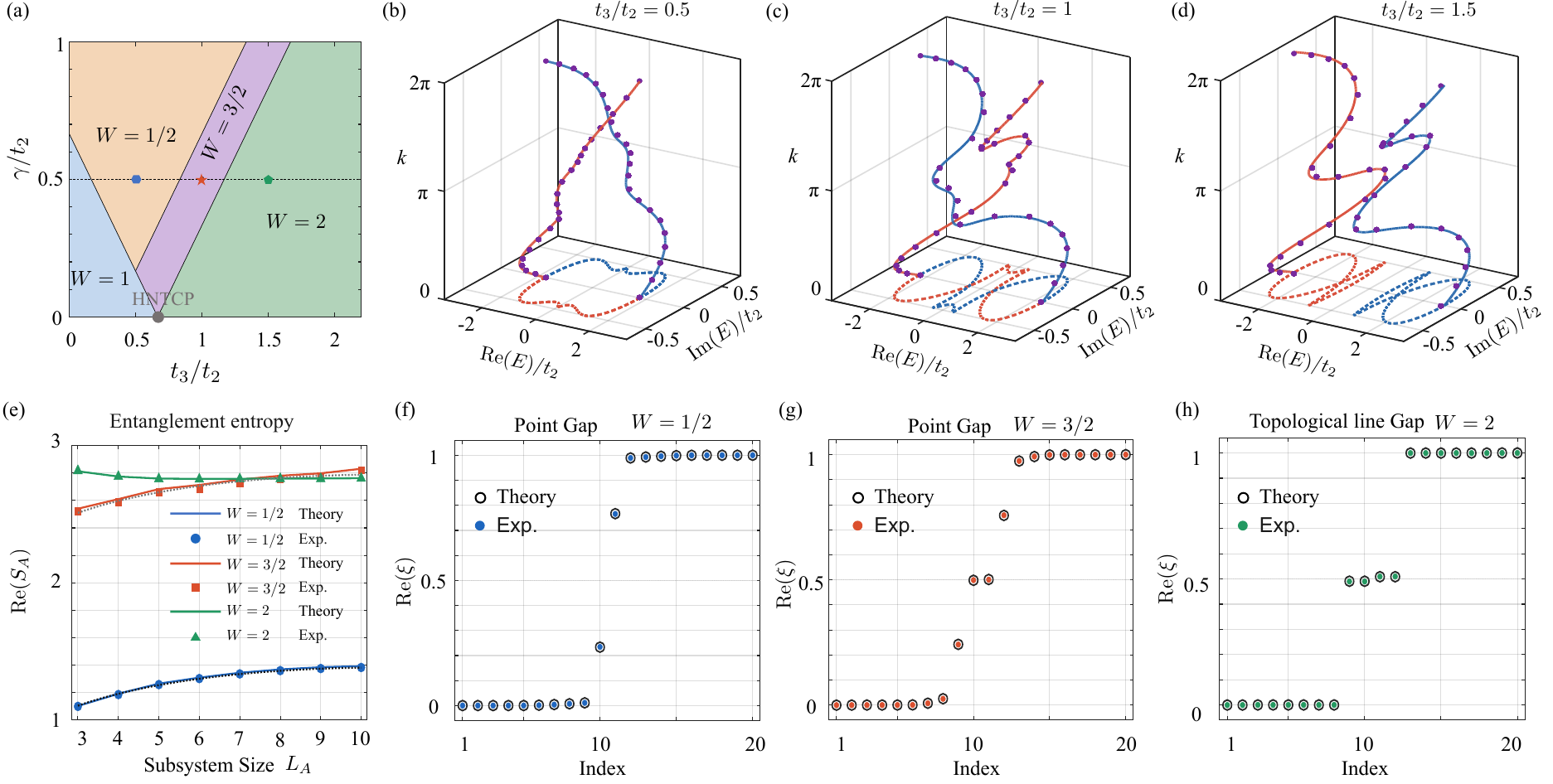}
\caption{Topology and entanglement of the extended non-Hermitian
SSH model ($t_1=t_2/3$).
(a) Topological phase diagram in the $(t_3/t_2,\gamma/t_2)$ plane.
The Hermitian nontrivial critical point (HNTCP) has $\mu=1$.
Colored symbols mark the experimental parameters.
(b)--(d) Complex energy spectra for $t_3/t_2=1/2$, $1$, and $3/2$,
respectively, with $\gamma/t_2=1/2$.
Solid curves and symbols denote theoretical predictions and
experimental results, respectively. Dashed curves show the
projections onto the complex energy plane.
(e) Real part of the entanglement entropy as a function of
subsystem size $L_A$. The black and gray dotted curves indicate
the logarithmic scaling
${\rm Re}(S_A)=\frac{1}{3}\ln[(L/\pi)\sin(\pi L_A/L)]+b$
for the point-gap phases with $W=1/2$ and $3/2$, respectively,
with $b$ determined separately for each phase.
(f)--(h) Real parts of the entanglement spectra corresponding
to (b)--(d), respectively, for $L_A=10$.
The total system size is $L=21$.}
\label{fig4}
\end{figure*}

\emph{Topology and entanglement of the non-Hermitian SSH model}.---
We first consider the non-Hermitian SSH model with $t_3=0$.
In the Hermitian limit ($\gamma=0$), the transition between the
topologically nontrivial and trivial insulating phases occurs at
$t_1=t_2$, corresponding to a topologically trivial critical
state with $\mu=0$~\cite{Lin2026Critical}.
As nonreciprocity is introduced, the Hermitian critical point at $t_1=t_2$ extends into a finite point-gap phase with $W=1/2$, bounded by the two exceptional-point lines $t_1=t_2\pm\gamma$~\cite{OrtegaTaberner2023}. As shown in Fig.~\ref{fig3}(a), this point-gap phase separates
two real-line-gapped phases with winding numbers
$W=1$ and $0$.

Experimentally, we implement a non-Hermitian SSH lattice
with $L=15$ unit cells under PBCs. By tuning the intracell
resistance $R_1$ to 1500, 750, and $250~\Omega$,
we realize three distinct phases at $t_1/t_2=1/3$, $2/3$,
and 2, respectively, as indicated by the colored symbols
in Fig.~\ref{fig3}(a). The detailed circuit parameters are
listed in Table~S1 of the Supplemental Material.
The complex-energy spectra reconstructed from the measured
voltage dynamics agree well with theoretical predictions
(Figs.~\ref{fig3}(b)--\ref{fig3}(d)).
Although the two line-gap phases share the same type of
energy gap, their distinct topology is revealed by the
entanglement spectrum.

To characterize the entanglement properties at half filling,
we construct the biorthogonal projector onto the occupied
states~\cite{Herviou2019,OrtegaTaberner2022,OrtegaTaberner2023},
\begin{equation}
P=\sum_{n\in\mathrm{occ}}|R_n\rangle\langle L_n|,
\label{eq:projector}
\end{equation}
where $|R_n\rangle$ and $\langle L_n|$ are the
biorthogonally normalized right and left eigenstates
of the reconstructed real-space Hamiltonian.
For the line-gap phases, we occupy all states with
$\operatorname{Re}E_n<0$.
For the point-gap phases, we select one occupied state
at each momentum by continuously following the energy
branch starting from the eigenstate with
${\rm {Re}}E<0$ at $k=0$ over $k\in[0,2\pi)$.
Restricting $P$ to a subsystem $A$ of $L_A$ consecutive
unit cells yields the correlation matrix $C_A$,
whose eigenvalues $\xi_n$ constitute the biorthogonal
entanglement spectrum.
The corresponding entanglement entropy is given by
\begin{equation}
S_A=-\sum_n\left[
\xi_n\ln\xi_n+(1-\xi_n)\ln(1-\xi_n)
\right].
\label{eq:entropy}
\end{equation}
Here, we focus on the real parts of these entanglement
quantities for the corresponding fermionic Gaussian
states.

Figs.~\ref{fig3}(f)--\ref{fig3}(h) show the reconstructed
entanglement spectra for $L_A=7$. The topological line-gap phase ($W=1$) hosts a pair of midgap
entanglement modes near $\xi=1/2$, whereas the trivial
line-gap phase ($W=0$) exhibits no such modes.
The point-gap phase ($W=1/2$) exhibits no midgap
entanglement modes, consistent with the entanglement spectrum
of its Hermitian critical counterpart with $\mu=0$
(Fig.~S1(c) of the Supplemental Material).

As shown in Fig.~\ref{fig3}(e), the entanglement entropies
of both line-gap phases remain nearly independent of $L_A$,
consistent with the area law. By contrast, the point-gap
phase retains the logarithmic entanglement-entropy scaling
characteristic of Hermitian gapless critical states
\cite{Vidal2003,Lin2024Entropy},
\begin{equation}
{\rm {Re}}(S_A)\sim
\ln\left[
\frac{L}{\pi}\sin\left(\frac{\pi L_A}{L}\right)
\right].
\label{eq:log_scaling}
\end{equation}
Thus, despite their distinct energy spectra, the point-gap
phase shares the characteristic entanglement scaling of its
topologically trivial Hermitian critical counterpart.

\emph{Topology and entanglement of the extended non-Hermitian
SSH model}.---
We now introduce long-range hoppings ($t_3\neq 0$) to
explore the entanglement properties associated with
nontrivial critical topology. For $t_1/t_2=1/3$, the
interplay between long-range hoppings and nonreciprocity
gives rise to four topological phases with winding numbers
$W=1$, $1/2$, $3/2$, and $2$, as shown in
Fig.~\ref{fig4}(a). In the Hermitian limit ($\gamma=0$),
the gapless critical point at $t_3/t_2=2/3$ separates
phases with winding numbers $\nu=1$ and $2$, and corresponds to a
topologically nontrivial critical state with
$\mu=1$~\cite{Lin2026Critical}. Upon introducing nonreciprocity, the Hermitian
critical point extends into a finite point-gap phase
with $W=3/2$. At stronger nonreciprocity, an additional
point-gap phase with $W=1/2$ emerges in the phase
diagram (Fig.~\ref{fig4}(a)).

Experimentally, the $W=1$ phase at $t_3=0$ was
characterized in the short-range model discussed above.
For the extended model, we implement a lattice with
$L=21$ unit cells under PBCs. By varying the resistance
$R_3$, we access the phases with $W=1/2$, $3/2$, and $2$
(Figs.~\ref{fig4}(b)--\ref{fig4}(d)).
The detailed circuit parameters are listed in Table~S2
of the Supplemental Material.

The reconstructed entanglement spectrum of the
$W=1$ phase at $t_3=0$ exhibits a pair of topological
midgap modes near $\xi=1/2$, while the $W=2$ line-gap
phase exhibits two pairs. Among the point-gap phases,
the $W=1/2$ phase has no topological midgap modes,
whereas the $W=3/2$ phase supports a pair near
$\xi=1/2$. This distinction is consistent with the
entanglement spectra of their Hermitian critical
counterparts with $\mu=0$ and $1$, respectively.

Despite their distinct entanglement spectra, both point-gap phases exhibit the logarithmic entanglement
scaling described by Eq.~\eqref{eq:log_scaling}, in contrast to the area-law behavior of the $W=2$ line-gap phase [Fig.~\ref{fig4}(e)].
These observations demonstrate that the entanglement signatures of topologically distinct Hermitian critical states persist in the corresponding non-Hermitian point-gap phases.

\emph{Conclusion}.---
In summary, we have experimentally observed critical
entanglement in topologically distinct non-Hermitian
point-gap phases using topolectrical circuits.
By reconstructing the biorthogonal entanglement properties
from the measured voltage dynamics, we find that the
line-gap phases exhibit area-law entanglement, whereas
the point-gap phases with $W=1/2$ and $3/2$ retain the
logarithmic entanglement scaling characteristic of
Hermitian critical states.
Despite their shared logarithmic scaling, only the
$W=3/2$ point-gap phase hosts a pair of midgap
entanglement modes, mirroring the topological distinction
between the corresponding Hermitian critical states
with $\mu=0$ and $1$.
These findings reveal that non-Hermiticity can extend
critical entanglement beyond Hermitian phase boundaries
while preserving the distinct topological signatures
of the underlying critical states.
Our work opens new avenues for exploring the interplay
between topology, criticality, and entanglement in non-Hermitian systems.

\begin{acknowledgments}
 The authors thank for the positive comments and helpful suggestions from Qian Li. This work was supported by the National Natural Science Foundation of China (Grant No.~12604036) and the Fundamental Research Program of Shanxi Province (Grant No.~202603021220609).
\end{acknowledgments}

\end{document}